\documentclass{iopjournal}

\usepackage[backend=biber,sorting=none]{biblatex}
\usepackage{siunitx}
\usepackage{amsmath,amssymb,amsfonts}

\begin{document}

\articletype{Topical Review} 

\title{Physical Scaling Laws and System Limits of \\ Modern
Micro-Electro-Mechanical Systems (MEMS)}

\author{Martin Knaup$^{1}$\orcid{0009-0009-7725-0618}
and Rüdiger G. Ballas$^{1,*}$\orcid{0000-0001-8187-3476}}

\affil{$^1$Department of Engineering Sciences, Wilhelm Büchner Hochschule,
D 64295 Darmstadt, Germany}


\affil{$^*$Rüdiger G. Ballas.}

\email{ruediger.ballas@wb-fernstudium.de}

\keywords{scaling laws, reliability, noise, construction, transduction, system
design}

\begin{abstract}
Micro-electro-mechanical systems (MEMS) integrate mechanical structures,
transduction mechanisms, and electronics on a single miniaturized platform.
While ongoing miniaturization increases integration density and performance
potential, it also intensifies the impact of surface effects, thermal
phenomena, and noise, which can limit sensitivity, functionality, and
reliability. This study investigates how physical scaling laws affect the
performance of electrostatic, piezoelectric, thermal, and mechanical MEMS. It
aims to identify the key trade-offs introduced by miniaturization and to derive
general design principles for future high-performance MEMS devices.
A comprehensive review of current literature was conducted to analyze the
influence of scaling effects on MEMS behavior. The study examines their impact
on dynamics, noise characteristics, robustness, and energy efficiency across
different transduction principles. The findings are synthesized into a
system-level perspective to identify common challenges and opportunities.
The analysis shows that MEMS performance is governed not by individual
parameters alone but by the interaction between mechanics, packaging, and
electronics. As device dimensions shrink, trade-offs between dynamic
performance, noise reduction, and reliability become increasingly pronounced.
Hermetic wafer-level packaging, hybrid transduction concepts, and non-linear
control strategies emerge as key approaches for overcoming physical
limitations. The results emphasize that MEMS miniaturization should be treated
as an interdisciplinary systems-engineering challenge rather than a purely
component-level problem. Consequently, the study provides a design-oriented
framework that supports the development of future MEMS technologies by
integrating mechanical, electronic, and packaging considerations.
\end{abstract}

\vspace{2mm}
\noindent
Funding statement: This study was not funded by any foundation. This work was
carried out as part of the Master’s programme, a lecture series at Wilhelm
Büchner
University, Darmstadt, Germany. The authors,
Martin Knaup and Rüdiger G.
Ballas, received no financial support for this
work.

\vspace{2mm}
\noindent
Ethical Compliance: All procedures performed in studies involving human
participants were in accordance with the ethical standards of the
institutional and/or national research committee and with the 1964 Helsinki
Declaration and its later amendments or comparable ethical standards.

\vspace{2mm}
\noindent
Data Access Statement: The manuscript does not include additional data
supporting the research. The necessary data have been achieved from the
reference list.

\vspace{2mm}
\noindent
Conflict of Interest declaration: The authors declare that they have no
affiliations with or involvement in any organization or entity with any
financial interest in the subject matter or materials discussed in this
manuscript.

\section{Introduction}
Many high-tech sectors, such as medical technology,
industrial automation, and aerospace MEMS (micro-electro-mechanical systems),
form an indispensable technological foundation. They are based on the
integration of mechanical structures on a micro- to sub-micrometer scale with
electronic circuits, thereby enabling the development of compact,
energy-efficient, and highly sensitive sensors and actuator systems. However,
early studies have already shown that miniaturization entails physical effects
that influence both performance and reliability~\cite{Spearing2000},
\cite{Cullinan2012}.

Unlike at the macroscopic scale, where inertial forces and mass dominate, in
MEMS, surface forces, damping mechanisms, and noise processes take precedence
as structural dimensions decrease. Electrostatic actuators benefit from
reduced distances, piezoelectric thin films exhibit thickness-dependent
material constants, and thermomechanical noise imposes fundamental detection
limits~\cite{Mohd-Yasin2021}. Consequently, electrostatic, piezoelectric,
thermal, and mechanical effects have emerged as the dominant domains of
physical
scaling.

At the same time, phenomena such as stiction (adhesion-induced sticking of
moving parts), cracking, and aging effects are directly linked to the
increasing surface-to-volume ratio~\cite{Huang2012}, \cite{Hossain2024}. These
effects
demonstrate that MEMS performance cannot be understood at the component level
alone but only through the interaction of mechanical structures, packaging,
and electronics.

Against this background, this paper addresses the central research question:
How
do physical scaling laws influence the functionality, sensitivity, and
reliability of MEMS sensors, and what limitations and opportunities arise for
their further development towards the NEMS (nano-electro-mechanical systems)
domain?

The central thesis is that physical scaling laws not only impose limitations, 
but also create new opportunities through the targeted selection of materials,
hybrid transduction approaches, and innovative fabrication routes, thereby
enabling MEMS performance to surpass established limits. The study
distinguishes itself from domain-specific optimization approaches by
examining scaling at the level of physical laws. The focus is on how
miniaturization influences coupling, damping, noise, and stability as well as
on the parameters governing these relationships.

This is followed by an introduction to the fundamental principles of
transduction (Section~\ref{sec:Grundlagen}). Building on this, the relevant
physical scaling laws are presented (Section~\ref{sec:Skalierungseffekte}).
These laws are then applied in real-world technological contexts by examining
their effects under mechanical, thermal, and material-related stressors
(Section~\ref{sec:Physikalische Skalierungseffekte}). Overarching trade-offs
and system-level implications are synthesised before the conclusions and future
perspectives are discussed (sections~\ref{sec:Diskussion}
and~\ref{sec:Ausblick}). The aim is to derive cross-cutting design implications
from these relationships, which may serve as a systemic design framework for
scaling MEMS architectures.

\section{Basics}
\label{sec:Grundlagen}
Before examining the specific scaling effects in detail, it is necessary to
clearly define the fundamental concepts. This chapter presents the theoretical
foundations of micro- and nano-electro-mechanical systems (MEMS/NEMS),
describes
the most important transduction principles, and introduces the key physical
scaling laws. In doing so, it establishes a conceptual framework for the
analysis presented in Section~\ref{sec:Skalierungseffekte}.

\subsection{Definition and distinction between MEMS and NEMS}
\begin{figure}[h]
\centering
\includegraphics[scale=1.16]
{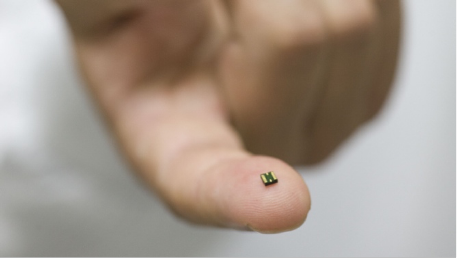}
\caption{MEMS sensor manufactured by Bosch (reproduced
from~\cite{Dendler2026}).}
\label{fig:MEMS_Bosch}
\end{figure}

MEMS refer to devices that combine mechanical structures at the microscale
($\SI{1}{}$--$\SI{100}{\micro\metre}$) with integrated electronics.
Figure~\ref{fig:MEMS_Bosch} illustrates a complete sensor system
that incorporates
an electromechanical component.
Typical manufacturing processes for MEMS include surface and bulk
micromachining, which are performed in a
manner compatible with Complementary Metal Oxide Semiconductor (CMOS)
technology. On this technological foundation, MEMS have been widely adopted in
industrial applications since the 1990s, for example in inertial sensors,
pressure sensors,
and radio-frequency (RF) components~\cite{Yazdi1998}, \cite{Judy2001}.

\begin{figure}[h]
\centering
\includegraphics[scale=0.6]
{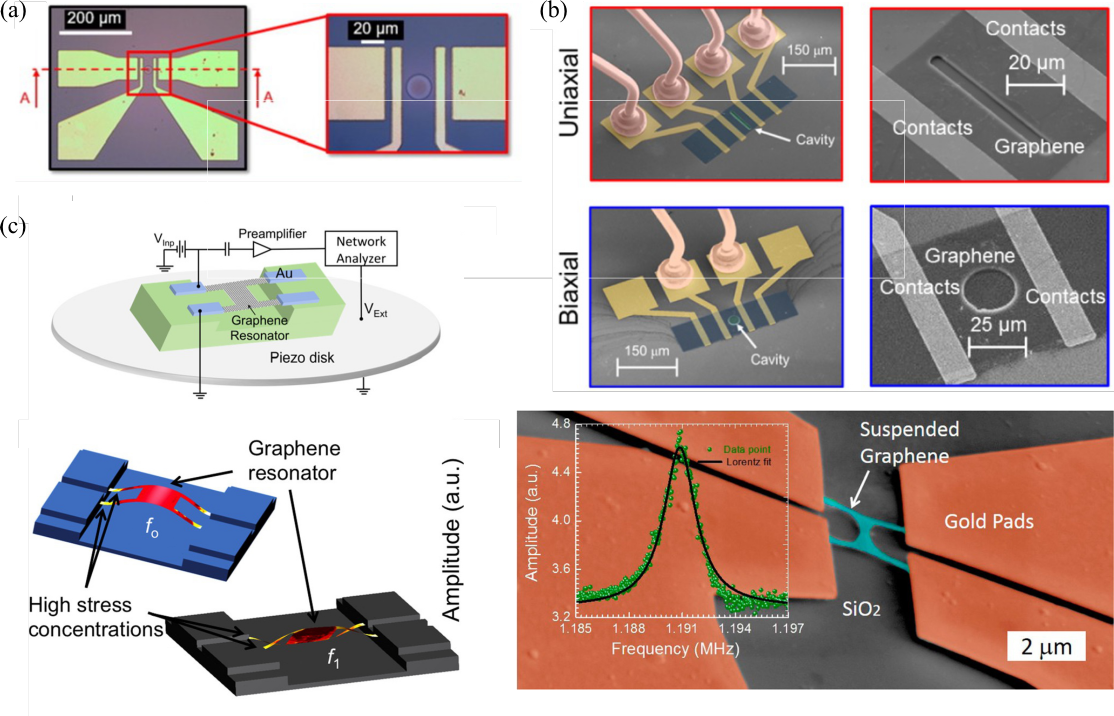}
\caption{\textbf{(a)} Optical microscope image of a piezoresistive NEMS
pressure sensor featuring a cantilevered graphene membrane. \textbf{(b)} SEM
images (scanning electron microscopy) of piezoresistive NEMS pressure sensors
based on single-layer graphene cantilevered over etched rectangular or circular
$\mathrm{SiO}_2$ cavities. \textbf{(c)} Ultrasensitive piezoresistive
transduction at room temperature in a graphene NEMS. This part of the Figure
shows a schematic diagram of the measurement setup, a finite-element model, and
an SEM image of a fabricated cantilevered H-shaped graphene
resonator (reproduced from~\cite{Fan2024}).}
\label{fig:NEMS}
\end{figure}

The consistent pursuit of miniaturization leads to nano-electro-mechanical
systems (NEMS) with characteristic dimensions in the nanometer range (see
Figure~\ref{fig:NEMS}). While MEMS can, for the most part, still be described
by classical continuum mechanics, surface and quantum effects become
increasingly significant in NEMS~\cite{Ekinci2005}. This transition zone marks
the physical limits of miniaturization and forms a central reference point for
the evaluation of scaling effects.

\subsection{Functional principles of MEMS sensors}

MEMS sensors differ primarily in their underlying transduction
principles, which determine the conversion of physical quantities into
electrical signals. Four sensor types have been proven to be particularly
significant: capacitive, piezoelectric, resonant, and thermal. Each of these
concepts exhibits specific strengths and weaknesses that are relevant to
varying degrees because of miniaturization.

\begin{figure}[t]
\centering
\includegraphics[scale=1.0]
{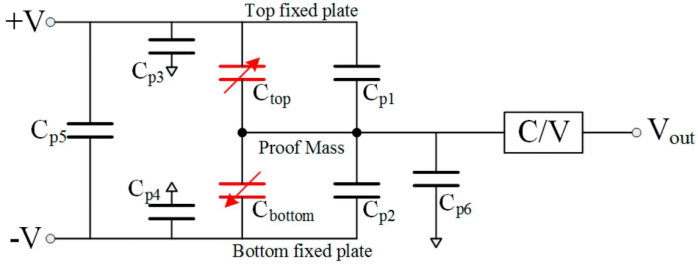}
\caption{Schematic diagram of a capacitive MEMS
accelerometer (reproduced from~\cite{Dong2018}).}
\label{fig:Kapazitive MEMS}
\end{figure}

Capacitive MEMS sensors are based on the displacement of movable electrodes,
which produces a measurable change in capacitance 
(Figure~\ref{fig:Kapazitive MEMS}). They are
characterized
by
high linearity, low power consumption, and good CMOS
compatibility~\cite{Yazdi1998}. However, pull-in instability and non-linear
coupling phenomena in electrostatic MEMS limit the achievable sensitivity under
extreme miniaturization~\cite{Chuang2010}, whereas parasitic capacitances can
further reduce the effective signal change, thereby increasing the 
sensitivity~\cite{Dong2018}.

Particularly at small distances, non-linear coupling and damping effects become
increasingly significant, as demonstrated by studies on the scaling of
non-linear parameters in MEMS resonators~\cite{Meng2023}. Consequently,
capacitive sensors continue to form the backbone of many MEMS applications but
increasingly approach fundamental physical limits as miniaturization
progresses.

Piezoelectric sensors directly convert mechanical stress into
electrical charges. Although materials such as aluminium nitride (AlN) and lead
zirconate titanate (PZT) have long been established in this field, more recent
approaches have increasingly incorporated polymers such as polyvinylidene
fluoride
(PVDF)~\cite{Costa2023}, \cite{Habib2022}.

\begin{figure}[t]
\centering
\includegraphics[scale=0.98]
{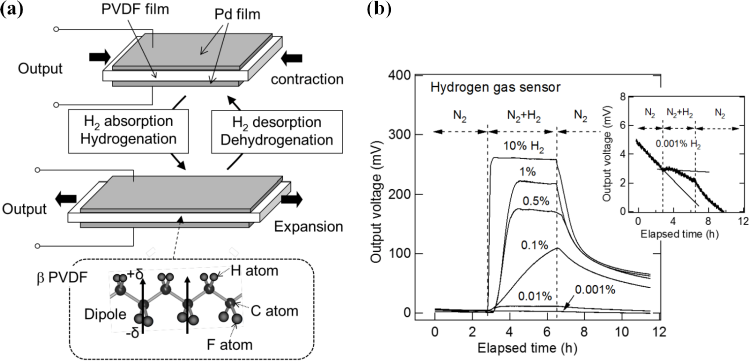}
\caption{\textbf{(a)} Schematic diagram of the piezoelectric hydrogen sensor
consisting of a PVDF layer and a palladium (Pd) layer. Hydrogen absorption in
the Pd layer induces a volume change, which is converted into an electrical
voltage through the piezoelectric effect of the PVDF.
\textbf{(b)} Output voltage (in \SI{}{\mV}) of the sensor as a function of time
for various $\mathrm{H}_2$ concentrations. The rapid and strongly
concentration-dependent response, including the detection of
$0.00$\SI{1}{\percent} $\mathrm{H}_2$ (shown enlarged in the inset),
demonstrates the high sensitivity and resolution achievable through
miniaturisation in scaled MEMS (adapted from~\cite{Costa2023}).}
\label{fig:Wasserstoffsensor}
\end{figure}

An example of the integration of piezoelectric effects into miniaturized MEMS
structures is shown in Figure~\ref{fig:Wasserstoffsensor}, which shows a
PVDF-based hydrogen sensor~\cite{Costa2023}.

Thin-film materials such as AlN are characterized by high--frequency stability
and good integrability in MEMS applications~\cite{Rosso2026}. However, recent
studies have shown that decreasing the film thickness leads to mechanical
stress
states,
substrate clamping, and altered electric field distributions, all of which
reduce the piezoelectric response and consequently decrease the
sensitivity~\cite{Ciers2024}. Polymer-based approaches offer improved noise
density but are mechanically less robust. Overall, the piezoelectric principles
strongly depend on both the material system and its scaling.

Resonant MEMS sensors utilize changes in the natural frequency of mechanical
structures as measurement parameters. Frequency-based methods provide high
resolution because frequencies can be measured with high precision and are
less susceptible to drift than static offsets. In the context of increasing
miniaturization, research indicates that resonant sensor concepts are
particularly scalable and exhibit low--noise characteristics owing to their
underlying physical principle~\cite{Cullinan2012}, \cite{Dinh2024}. However, in
very
small dimensions, resonant structures become increasingly sensitive to
non-linear effects and damping losses.

\begin{figure}[h]
\centering
\includegraphics[scale=0.9]
{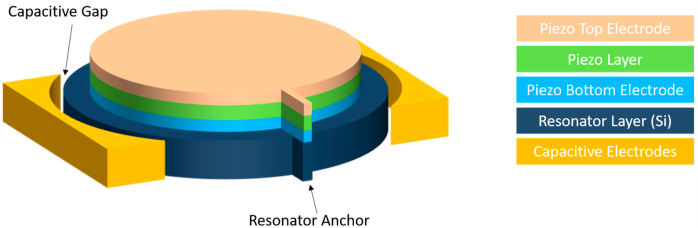}
\caption{Schematic 3D representation of a hybrid resonant MEMS sensor featuring
combined capacitive and piezoelectric readout. The disc-shaped resonator
consists of a silicon layer with an integrated piezoelectric layer (green),
upper and lower Pt electrodes, and radially arranged capacitive gaps. The
readout mechanism couples mechanical vibrations to electrical signals through
two complementary transduction principles (reproduced from~\cite{Zaman2024}).}
\label{fig:Hybrid}
\end{figure}

\begin{figure}[h]
\centering
\includegraphics[scale=0.9]
{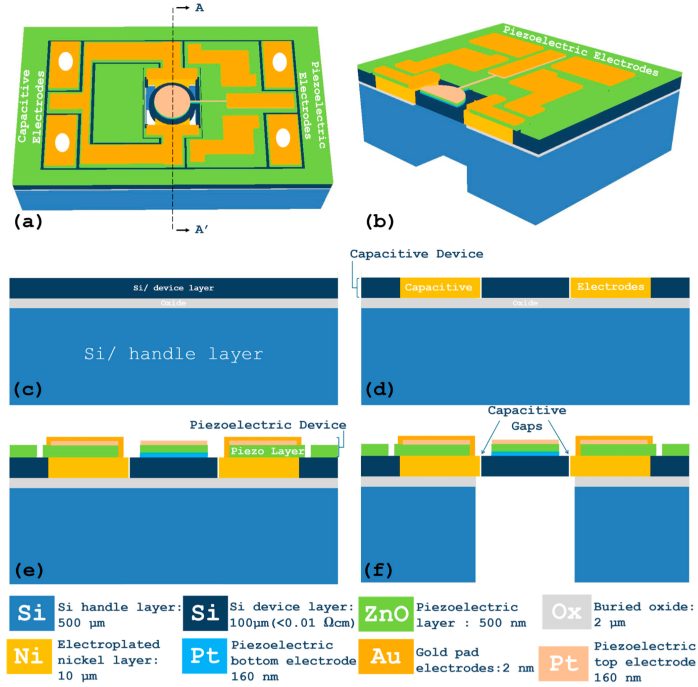}
\caption{\textbf{(a)} Top view of a hybrid MEMS resonator with integrated
piezoelectric and capacitive readout. \textbf{(b)} Perspective view of the
device arrangement on the chip surface. \textbf{(c--f)} Layer structure and
fabrication steps used to realise the sensor, including a silicon substrate,
oxide layer, piezoelectric ZnO layers, and gold and platinum electrodes.
Overview of the materials employed and their corresponding
thicknesses (reproduced from~\cite{Zaman2024}).}
\label{fig:Fertigung}
\end{figure}

Electrostatic coupling, reduced spacing, and packaging-induced damping
mechanisms can significantly affects the vibration behavior and frequency
stability~\cite{Zhang2007}, \cite{Wang2022}. Recent studies on hybrid
resonators
have combined capacitive and piezoelectric readout mechanisms to partially
overcome
these limitations~\cite{Zaman2024}. Such hybrid concepts demonstrate both the
scaling potential of resonant MEMS and the physical and technological
challenges associated with further miniaturization. The basic operating
principle of a hybrid MEMS resonator is illustrated in Figure~\ref{fig:Hybrid}
using a spatially layered structure, and the corresponding fabrication
process and layout design are summarized in
Figure~\ref{fig:Fertigung}.

\begin{figure}[t]
\centering
\includegraphics[scale=0.25]
{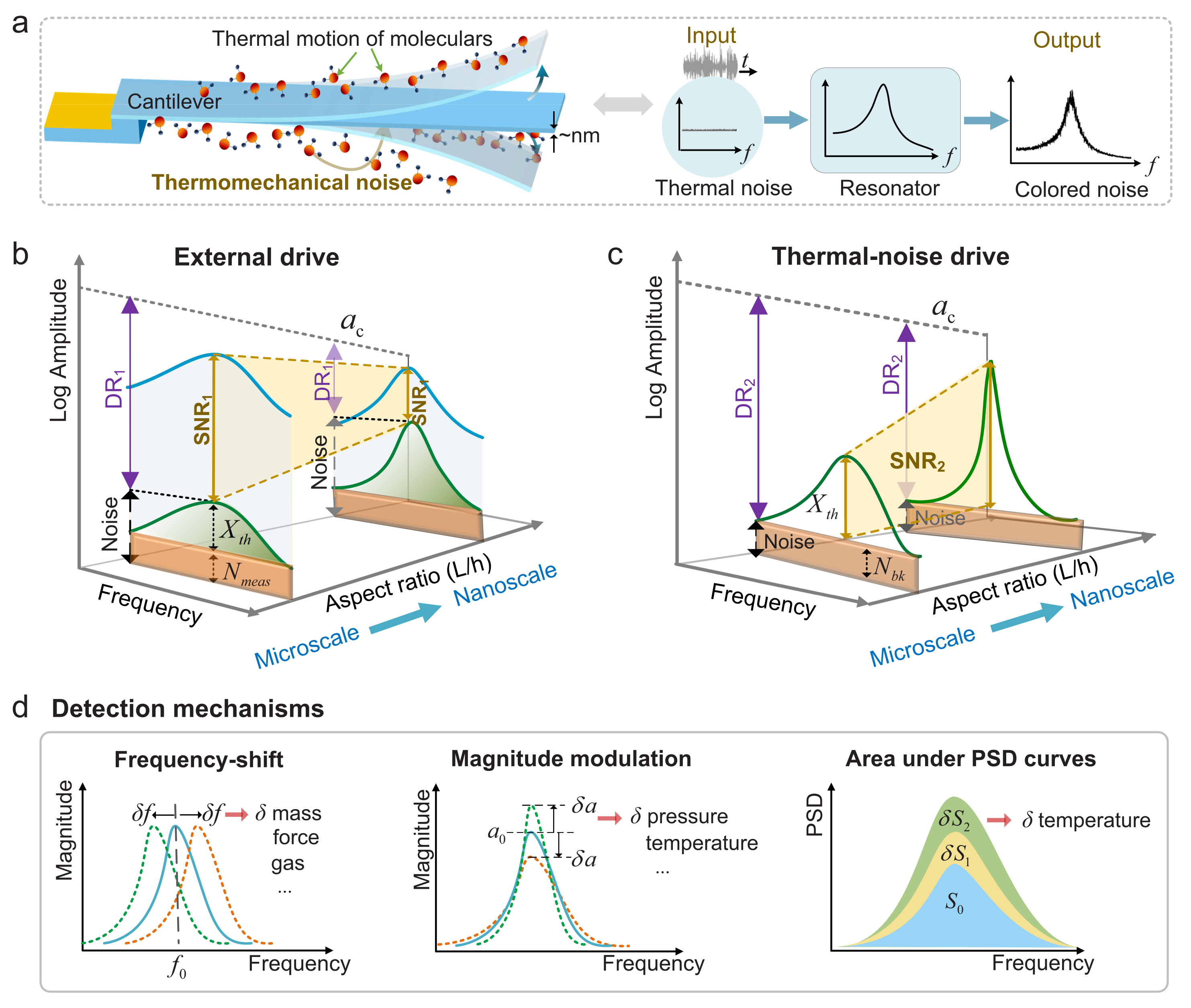}
\caption{\textbf{(a)} Schematic representation of a cantilever-based resonator
driven by thermomechanical noise (random thermal motion of molecules).
\textbf{(b)} Comparison with an externally excited sensor: the blue line shows
the response to an external excitation signal, whereas the green line
represents the response to thermal noise $X_{\mathrm{th}}$. The noise floor is
composed of $X_{\mathrm{th}}$ and the measurement noise $N_{\mathrm{meas}}$.
\textbf{(c)} Comparison with a purely thermally driven sensor, where
$X_{\mathrm{th}}$ constitutes the actual sensor signal and $N_{\mathrm{bk}}$
the background noise level. The purple arrows indicate the dynamic ranges
($\mathrm{DR}_1$, $\mathrm{DR}_2$), while the yellow arrows denote the
corresponding signal-to-noise ratios ($\mathrm{SNR}_1$, $\mathrm{SNR}_2$).
\textbf{(d)} Three detection mechanisms for noise-analytical sensor systems:
resonance frequency shifts, modulation of the resonance amplitude, and changes
in the area under the power spectral density (PSD) curve, for example due to
temperature variations (reproduced from~\cite{Wang2022}).}
\label{fig:Resonator}
\end{figure}

Thermal MEMS utilize temperature gradients or heat flows for signal generation
and is characterized by structural simplicity. However, miniaturization
has clear physical limitations, such as energy consumption, heat conduction
losses,
and thermomechanical noise, which limit the dynamics and accuracy at the
nanoscale~\cite{Spearing2000}. In resonant designs, fundamental thermal noise
increasingly becomes the dominant limiting factor as structural dimensions
decrease~\cite{Qiao2024}. Therefore, thermal MEMS illustrate how
functional
scaling advantages gradually transition into noise-induced limitations. The
underlying physical mechanism is the coupling between the thermal excitation,
resonator dynamics, and signal-to-noise ratio (SNR). These relationships
form the basis of the schematic classification shown in
Figure~\ref{fig:Resonator}.

The operating principles discussed above demonstrate that no universal sensor
concept
exists for MEMS scaling. Capacitive sensors provide high linearity and simple
readout structures but are sensitive to parasitic capacitances and
scaling-induced spacing variations. Piezoelectric systems enable direct
electromechanical transduction with high signal amplitudes, although their
performance strongly depends on material properties and integration
constraints. Resonant approaches offer exceptionally high resolution through
frequency-based readout but become increasingly susceptible to damping
mechanisms and non-linear effects with ongoing miniaturisation. In
contrast, thermal
sensors benefit from structural simplicity and rapidly approach the
physical limits imposed by the energy consumption and thermomechanical noise.

Therefore, each of these principles leads to specific physical
scaling
challenges, which are systematically analyzed below on the basis of general
physical laws.

\subsection{Physical scaling laws}

The transduction principles described were not invariant under structural
miniaturization. As the characteristic dimensions decrease, force equilibria
shift, surface phenomena increasingly dominate, and volume effects together
with non-linear noise processes become more significant. The following scaling
laws provide a theoretical framework to describe these changes both
quantitatively and qualitatively.

The surface-to-volume ratio significantly increased as the component dimensions
decreased. Consequently, surface forces, friction, and stiction become
increasingly dominant at the MEMS scale relative to volumetric
effects~\cite{Spearing2000}. Recent studies in materials science further
emphasize that interface roughness and structural defects play a crucial role
in the long-term reliability of MEMS components~\cite{Hossain2024}.
Therefore, the
surface-to-volume ratio is a major limiting factor for the
durability of miniaturized systems.

The natural frequencies of mechanical structures increase as their dimensions
decrease because the stiffness scales disproportionately relative to the mass.
Consequently, smaller MEMS resonators can achieve substantially higher natural
frequencies~\cite{Yazdi1998}. While this behavior enables sensors with
improved dynamic performance, it also reduces the mechanical stability and
signal
intensity~\cite{Cullinan2012}. As a result, a fundamental trade-off emerges
between the operational speed and structural robustness.

The electrostatic forces increase with decreasing electrode spacing according
to
$\propto 1/d^{2}$. Although this behavior improves actuation efficiency, it
simultaneously enhances non-linear distortions and may lead to pull-in
instability once the critical voltage is exceeded~\cite{Chuang2010}. These
effects impose significant limitations on the resonator
performance~\cite{Afshar2022}. Therefore, electrostatic scaling illustrates
a
trade-off between a high actuation efficiency and functional stability.

In piezoelectric MEMS, the effective material constants (e.g. the $d$ and $g$
coefficients) depend strongly on the thin-film thickness. Studies have
indicated, 
that
in
ultrathin films, interfaces, grain structures, defects, and surface effects
increasingly govern macroscopic material
properties~\cite{Rosso2026}, \cite{Liu2025}. Although thin films provide
excellent
integrability, these scaling effects impose fundamental limits on
the sensitivity
and long-term reliability.

Heat conduction scales unfavorably with decreasing dimensions because the heat
capacity of the system decreases. Johnson noise and thermomechanical noise
limit achievable detection sensitivity~\cite{Mohd-Yasin2021}. In
nanoscale structures, thermal effects are the dominant
limiting factor~\cite{Cullinan2012}. Thermal scaling effects are, therefore, 
closely connected to the fundamental question of whether further
miniaturization of certain sensor concepts remains physically feasible.

Noise increases disproportionately in miniaturized structures because useful
signal levels decrease with scaling, whereas $1/f$ noise and thermomechanical
fluctuations become progressively more dominant~\cite{Ali2025}.

Studies on piezoelectric MEMS microphones further demonstrate that geometric
parameters such as diaphragm thickness and electrode layout significantly
influence the noise behavior and linearity~\cite{Horowitz2007},
\cite{Rufer2024}. Therefore, noise
is no longer regarded merely as a secondary effect, but rather as a
fundamental physical limitation of MEMS miniaturization.

The scaling laws demonstrate that miniaturization inherently involves a balance
between opportunities and limitations. While it enables higher dynamics and
improved coupling, it is simultaneously constrained by noise, stiction, and
material degradation. These findings provide the foundation for the detailed
analysis in Section~\ref{sec:Skalierungseffekte}, in which the effects on
electrostatic, piezoelectric, thermal, and mechanical systems are examined in
greater depth.

\section{Effects of scaling}
\label{sec:Skalierungseffekte}

As miniaturization progresses, the physical boundary conditions of
microstructured systems fundamentally change: surface and interfacial effects
such as adhesion, roughness, and thin-film behavior increasingly dominate over
volumetric material properties~\cite{Spearing2000}. The mechanical, electrical,
and
thermal properties are affected alike, which becomes particularly evident in
the system response of the MEMS components. Table~\ref{tab:Parameter} provides
an
exemplary overview of how key influencing factors correlate with structural
dimensions, thereby establishing a physical framework for the subsequent
analysis of electrostatic non-linearities, piezoelectric interface effects,
thermal noise limits, and mechanical
losses~\cite{Spearing2000}, \cite{Cullinan2012}.

\begin{table}
\renewcommand{\arraystretch}{1.2}
\newcolumntype{P}[1]{>{\centering\arraybackslash}p{#1}}
\caption
{Scaling behavior of key physical parameters in MEMS structures as
a function of the structural size $L$ (according to~\cite{Spearing2000}).}
\label{tab:Parameter}
\centering
\begin{tabular}{P{1.2cm}P{4.4cm}P{1.6cm}P{6.2cm}}
\hline\noalign{\smallskip}
\textbf{No.}
&	\textbf{Parameters}
&	\textbf{Scaling by $L$}
&	\textbf{Comment}
	\\		
	\noalign{\smallskip}\hline\noalign{\smallskip}	
	1    
&   Length ($L$)      
&   $L^{1}$             
&   Fundamental						
	\\
	\noalign{\smallskip}\hline\noalign{\smallskip}
	2
&   Area ($A$)         
&   $L^{2}$         
&   Fundamental 							
	\\
	\noalign{\smallskip}\hline\noalign{\smallskip}
	3
&    Volume ($V$)
&    $L^{3}$
&    Fundamental
	\\
	\noalign{\smallskip}\hline\noalign{\smallskip}
	4    
&    Surface area/volume ($A/V$)      
&    $L^{-1}$             
&    Fundamental 						
	\\
	\noalign{\smallskip}\hline\noalign{\smallskip}
	5    
&    Mass ($M$)      
&    $L^{3}$             
&   independent of density 						
	\\
	\noalign{\smallskip}\hline\noalign{\smallskip}
	6    
&    Inertial force ($F=ma$)      
&    $L^{3}$             
&    scaled by mass 							
	\\
	\noalign{\smallskip}\hline\noalign{\smallskip}
	7
&    Maximum inertial stress ($\sigma$) 
&    $L^{1}$             
&    for constant acceleration 					
	\\
	\noalign{\smallskip}\hline\noalign{\smallskip}
	8	
&	Maximum centrifugal stress ($\sigma$)     
&    $L^{0}$             
&    for constant circumferential velocity 					
	\\
	\noalign{\smallskip}\hline\noalign{\smallskip}
	9	
&	Power ($P$)      
&    $L^{2}$             
&    Assumption as for mass 					
	\\
	\noalign{\smallskip}\hline\noalign{\smallskip}
	10
&	Power/volume ($P/V$)      
&    $L^{1}$             
&    also power per unit mass 					
	\\
	\noalign{\smallskip}\hline\noalign{\smallskip}
	11
&	structural natural frequency ($\omega$)
&    $L^{1}$
&    For a scale-independent $E$-modulus and density
	\\
	\noalign{\smallskip}\hline\noalign{\smallskip}
	12
&	Characteristic diffusion time ($t$)
&    $L^{0.5}$
&    For a constant diffusion coefficient
	\\
	\noalign{\smallskip}\hline\noalign{\smallskip}
	13
&	Electrostatic force ($F_{\mathrm{el}}$)      
&    $L^{2}$             
&    Assumption: constant permittivity and breakdown voltage 				
	\\
	\noalign{\smallskip}\hline\noalign{\smallskip}
	14
&	Acceleration due to electric force ($a_{\mathrm{el}}$)      
&    $L^{1}$             
&    from (13) and (5) 					
	\\
	\noalign{\smallskip}\hline\noalign{\smallskip}
	15
&	Magnetic force (electromagnet) ($F_{\mathrm{emag}}$)     
&    $L^{4}$             
&    Assumption: constant current density 					
	\\
	\noalign{\smallskip}\hline\noalign{\smallskip}
	16
&	Magnetic force (permanent magnet) ($F_{\mathrm{pmag}}$)      
&    $L^{3}$             
&    Assumption: constant magnetic flux density 					
	\\
	\noalign{\smallskip}\hline\noalign{\smallskip}
	17
&	Piezoelectric force ($F_{\mathrm{piezo}}$) 
&    $L^{2}$             
&    Assumption: constant piezoelectric constants and breakdown voltage
		\\
		\noalign{\smallskip}\hline\noalign{\smallskip}
	18
&	Thermal losses ($q_{\mathrm{th}}$) 
&    $L^{2}$             
&    For scale-independent heat transfer coefficients
	\\
	\noalign{\smallskip}\hline\noalign{\smallskip}
	19
&	Thermal shock resistance ($\Delta T_{\mathrm{crit}}$) 
&    $L^{1}$             
&    Scaled by the Biot number
	\\	
	\noalign{\smallskip}\hline\noalign{\smallskip}
\end{tabular}
\end{table}

Therefore, the performance of miniaturized systems does not depend on
a
single
material or geometric parameter, but rather on the interaction of multiple
scale-dependent effects. The decisive element is the system window, which
comprises the excitation spectrum, mechanical transfer function $H(f)$,
packaging-induced damping, and readout or control strategy. Only the
coherent interaction between these factors determines whether experimental
laboratory results can be reproducibly transferred to application-relevant
environments~\cite{Cullinan2012}. This perspective integrates the
materials-science aspects of MEMS scaling~\cite{Spearing2000}, nanoscale
physics and noise phenomena~\cite{Ekinci2005}, and systemic design and
reliability considerations~\cite{Cullinan2012} into a consistent framework for
deriving practice-oriented design rules.

The physical scaling effects in MEMS can be
characterized by the following system metrics: natural frequency, quality
factor, bandwidth, signal-to-noise ratio (SNR),
noise-equivalent amplitude (NEA), frequency and bias drift, and
robustness against shock, vibration, and aging.

The quality factor is primarily determined by the squeeze-film and anchoring
losses, 
and empirically depends on the cavity depth, ambient pressure, and leakage
rate.
The experimental and fitting data reveal a clear dependence of the quality
factor
($Q$) on the the vacuum level and cavity geometry~\cite{Liang2024}. Combined
modeling
and measurement studies further show that squeeze-film, anchor, and air damping
dominate the behavior of microstructured resonators, with direct dependencies
on the gap width, cavity depth, and ambient
pressure~\cite{Liang2024}, \cite{Zengerle2022}.
Packaging studies extend this relationship by introducing a temporal aspect:
the integrity of the hermetically sealed cavity governs the long-term stability
of the vacuum level and therefore the degradation behavior of the $Q$-factor.
Increasing leak rates lead to an exponential increase in the inverse $Q$-factor
with
leakage time~\cite{Xu2023}. Wafer-level packaging concepts incorporating
integrated electrical and optical feedthroughs additionally demonstrate that
hermetic sealing and controlled process management reduce air damping and
enhance the mechanical performance~\cite{Jo2022}.

The long-term reliability of microstructured resonators is constrained by the
material and process degradation. Defects, residual stresses, and gas
permeation modify the elastic and viscous properties of structures,
resulting in time-dependent changes in the quality factor, natural frequency,
and drift behavior~\cite{Huang2012}, \cite{Du2022}. Modeling studies on
vacuum-sealed
MEMS have further indicated that leakage and gas release lead to progressive
$Q$-factor
degradation, which can be quantitatively described using mathematical aging
models~\cite{Xu2023}. Concurrently, noise analyses reveal that thermal and
$1/f$ noises constitute robust early indicators of structural and
process-related degradation phenomena~\cite{Mohd-Yasin2021}.

The operating range considered here covers typical MEMS dimensions from
approximately $\SI{10}{\micro\metre}$ to several millimeters,
temperatures between $\SI{0}{\degreeCelsius}$ and $\SI{70}{\degreeCelsius}$,
and pressures ranging from $\SI{1}{\bar}$ down to the sub-$\SI{}{\milli\bar}$
regime. Within these scales, thermomechanical limitations and noise phenomena
largely determine system performance~\cite{Cullinan2012}. Below these orders of
magnitude, NEMS-specific mechanisms, including quantum and surface effects,
have become increasingly relevant, challenging the validity of continuum
mechanics
and influencing the fundamental design logic of MEMS~\cite{Ekinci2005}.

The following sections discuss electrostatic scaling with respect to
non-linearities and pull-in behavior (\ref{ssec:Elektrostatik}), piezoelectric
thin films and interfacial effects (\ref{ssec:Piezoelektrik}), thermal
contributions and noise limits (\ref{ssec:Thermik}), mechanical losses and
packaging influences (\ref{ssec:Mechanik}). Section~\ref{ssec:Rauschen}
summarises noise and reliability as practical operational limits of modern
MEMS.

\subsection{Electrostatic effects}
\label{ssec:Elektrostatik}

Electrostatic actuation and readout are the most widely used
transduction principles in MEMS, ranging from capacitive accelerometers to
micromirrors and resonators. Their widespread adoption is primarily due to CMOS
compatibility, low power consumption, and favorable scaling behavior. As the
electrode spacing decreases, the electrostatic force increases quadratically,
enabling highly compact and efficient actuation mechanisms.

However, as systems are further miniaturized, their inherent limitations become
increasingly significant. The electrostatic force exhibits a non-linear
dependence on displacement, which may lead to instabilities, particularly 
pull-in instability. This effect restricts the usable displacement
range and imposes stringent requirements on readout and control
algorithms~\cite{Chuang2010}.

The coupling between electrical energy and mechanical motion can be described
through the electrostatic energy balance. The fundamental relation
\begin{equation}
F=
\dfrac{1}{2}
\dfrac{\partial C}{\partial x}
U^{2}
\end{equation}
relates mechanical displacement to the capacitance gradient. For a
parallel-plate capacitor,
\begin{equation}
C=\dfrac{\varepsilon_{0}A}{d}
\end{equation}
which yields
\begin{equation}
F\propto
\dfrac{U^{2}}{d^{2}}.
\end{equation}
This behavior gives rise to the classical pull-in criterion: instability
occurs once the deflection exceeds approximately one-third of the electrode
gap, thereby defining a fundamental operational limit for capacitive MEMS
sensors~\cite{Chuang2010}.

\begin{figure}[t]
\centering
\includegraphics[scale=0.236]
{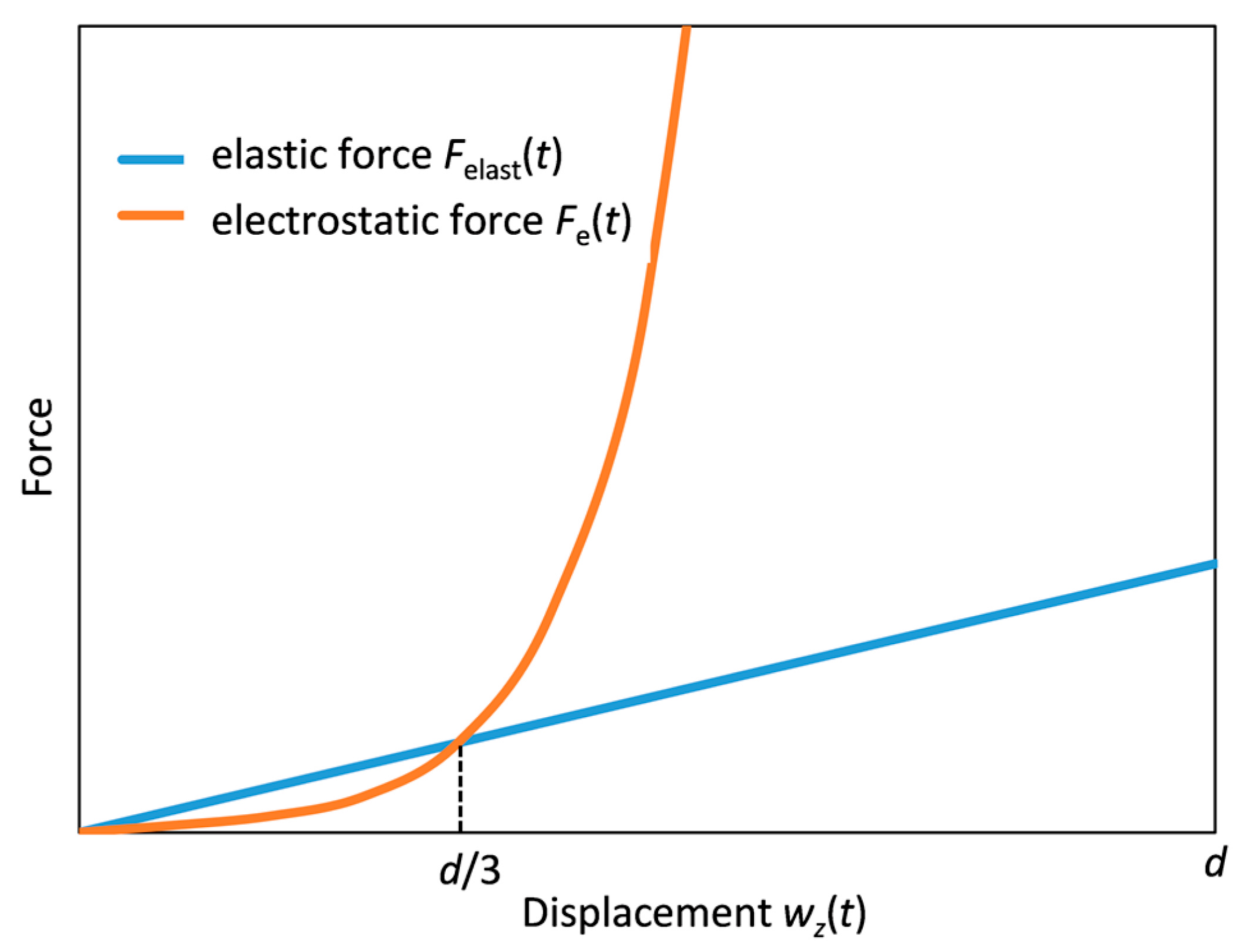}
\caption{Plot of the electrostatic force $F_{\mathrm{el}}$ (orange) and the
mechanical restoring force $F_{\mathrm{elast}}$ (blue) of a parallel-plate
actuator as functions of the deflection $w_{z}$. Their intersection defines the
equilibrium state; when the deflection reaches approximately one-third of the
gap width, pull-in instability occurs. Beyond this threshold, no stable
equilibrium can be maintained (reproduced from~\cite{Yang2023}).}
\label{fig:Kraft elektrostatisch}
\end{figure}

Recent studies on resonators have shown that narrow gaps significantly amplify
capacitively induced non-linearities, thereby limiting the linearity and
achievable amplitude~\cite{Afshar2022}. The underlying model characterizes the
amplitude limitations arising from the transducer non-linearities and explains
the
resulting deviations from crystal-based oscillators.

In practice, compensation approaches are increasingly being employed to
quantify
and
correct these effects. A recent implementation uses ``virtual accelerations''
to calibrate the scale factor of resonant MEMS accelerometers, thereby enabling
the characterization of non-linearities and drifts without altering the
physical pull-in limit~\cite{Zhai2023}.

Another strategy involves a combination of different transduction mechanisms.
Hybrid resonators that integrate piezoelectric and capacitive coupling reduce
feedthrough and parasitic effects, thereby alleviating electrostatic
limitations while maintaining high sensitivity~\cite{Zaman2024}.

\subsection{Piezoelectric effects}
\label{ssec:Piezoelektrik}

Piezoelectric MEMS directly convert mechanical stress into electrical charge
and can operate without an external bias voltage. In thin films, the effective
piezoelectric constants ($d_{ij}$, $g_{ij}$) increasingly deviate from their
bulk values because of the interfaces, crystallographic texture, defects, and
substrate
clamping. A recent review specifically emphasises these thickness- and
interface-related effects and demonstrates that, in AlN thin films, reliable
material parameters can only be obtained through a combined analysis of dynamic
and microstructural properties~\cite{Liu2025}.

The selection of suitable piezoelectric materials and fabrication processes for
MEMS applications is closely related to the scaling effects associated with
device architecture and material thickness. Figure~\ref{fig:MEMS
piezoelektrisch} illustrates these relationships by showing how different
microsystem engineering approaches -- additive, subtractive, and
integrative -- correlate with functional parameters, such as sensitivity,
dynamic
range, response speed, and shock tolerance (Figure~\ref{fig:MEMS
piezoelektrisch}a).

\begin{figure}[t]
\centering
\includegraphics[scale=0.75]
{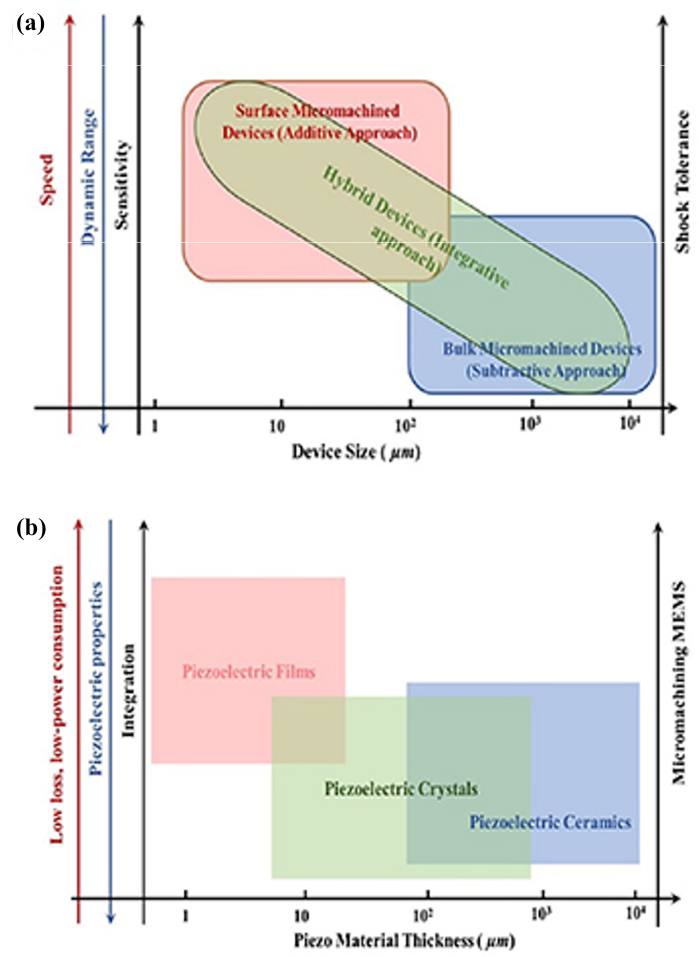}
\caption{Functional classification of piezoelectric MEMS with respect to
\textbf{(a)}
structural size and \textbf{(b)} material thickness (adapted
from~\cite{Qiao2024}).}
\label{fig:MEMS piezoelektrisch}
\end{figure}

Figure~\ref{fig:MEMS piezoelektrisch}b illustrates the
influence of material thickness on the integrability, energy efficiency, and
piezoelectric performance of various material classes. Thin piezoelectric films
provide excellent integration capabilities but exhibit lower electromechanical
coupling factors. In contrast, piezoelectric ceramics exhibit high
piezoelectric activity while offering only a limited miniaturization potential.
These scaling relationships constitute an important technological basis for
MEMS design.

The diversity of piezoelectric MEMS is exemplified by different material and
fabrication approaches. PVDF-based accelerometers achieve high charge
sensitivity while maintaining low noise density~\cite{Ge2023}, whereas
aerosol-deposited PZT layers enable highly compact designs with strong
electromechanical coupling~\cite{Gong2023}. Both approaches demonstrate the
extent to which the performance of piezoelectric systems depends on the chosen
fabrication process and the layer architecture.

Geometric parameters also directly influence key performance metrics such as
sensitivity, bandwidth, and noise behavior, as demonstrated by recent MEMS
microphone designs~\cite{Rufer2024}.

\subsection{Thermal effects}
\label{ssec:Thermik}

Thermal processes are intrinsically connected to the functionality of nearly
all MEMS technologies, both as intentional operating principles in thermal
sensors and as parasitic influences in capacitive, piezoelectric, and resonant
systems. As miniaturization progresses, thermodynamic equilibria shift, such
that temperature fluctuations and thermal noise become increasingly dominant.
These effects affect the energy efficiency, long-term reliability, and
fundamental
detection limits, thereby constituting major physical constraints for MEMS
operation.

The theoretical foundation is provided by the thermomechanical noise, which is
described by the Johnson--Nyquist relation:
\begin{equation}
v_{n}=
\sqrt{4k_{\mathrm{B}}TR\Delta f}
\end{equation}
where $k_{\mathrm{B}}$ is the Boltzmann constant, $T$ is the temperature, $R$
is the resistance, and $\Delta f$ is the bandwidth. Owing to the scaling
behavior
of
relevant physical quantities -- heat capacity scaling with $C\propto L^{3}$,
thermal conductivity with $G\propto L$, and surface power dissipation with area
$A$ -- thermal noise effects become increasingly dominant as structural
dimensions
shrink. The resulting thermomechanical noise defines the minimum detectable
signal variation; in particular in NEMS resonators, sensitivity
is
ultimately
constrained by intrinsic noise processes~\cite{Perello-Roig2018}.

Recent concepts depart from the traditional view of thermal noise as merely a
``disturbing noise process'', and intentionally exploit thermal noise
as
a driving mechanism. These approaches demonstrate that MEMS resonators
operate
entirely through thermally induced excitation, without any external driving
force -- a paradigm shift that, in combination with high aspect ratios and
optimized geometries, can even enhance signal-to-noise
ratios~\cite{Qiao2024}.

In addition to functional limitations, thermal effects also pose significant
challenges
for reliability and packaging technology. Differences in the coefficient of
thermal expansion (CTE) among the MEMS structure, substrate, housing, and
bonding layers generate mechanical stresses during temperature variations.
These stresses result in a frequency drift, calibration instability, and
premature material fatigue. Mohd-Yasin and Nagel further demonstrated that
thermal noise can serve as a diagnostic indicator, and analysis of the noise
spectrum enables early detection of delamination, crack formation, and
fatigue processes before functional degradation
occurs~\cite{Mohd-Yasin2021}.

Thermal scaling also affects the energy efficiency. Thermal sensors that rely
on
heating processes exhibit a significant increase in specific power dissipation
as they are miniaturized. At the same time, signal-to-noise ratios deteriorate
with smaller structures as relative fluctuations increase owing to lower
thermal
capacities. These effects limit the applicability of thermal MEMS concepts,
particularly in applications that require long-term stability, such as
inertial
sensors, oscillators, and gas sensors.

Forward-looking approaches combine materials with high thermal conductivity and
low CTE, minimize thermal mismatch losses in packaging, and integrate thermal
noise models at the design stage. They demonstrated that, when properly
addressed, thermal effects are not merely a limitation, but can also become a
functional component of state-of-the-art MEMS technologies.

\subsection{Mechanical effects}
\label{ssec:Mechanik}

Mechanical effects play a central role in determining the behavior of many
MEMS sensors because they govern the dynamic system response through natural
frequencies, stiffness, and damping. As miniaturization progresses, these
parameters evolve systematically: structural stiffness increases while
effective mass decreases, leading to a shift of resonance frequencies towards
higher values. Simultaneously, dissipative losses and sensitivity to materials
and manufacturing defects increase. Therefore, mechanical scaling 
introduces
a
trade-off between enhanced dynamic performance and reduced mechanical
robustness.

Fundamental relationships emerge from the dimension-dependent scaling of
flexural beam structures:
\begin{equation}
\omega_{0}=
\sqrt{\dfrac{k}{m}},
\quad
k\propto\dfrac{EI}{L^{3}},
\quad
m\propto\rho Lbt
\Rightarrow
\omega_{0}\propto\dfrac{t}{L^{2}}
\sqrt{\dfrac{E}{\rho}}
\end{equation}
This relationship demonstrates that reducing the structural length increases
the
natural frequency quadratically, whereas reducing the layer thickness decreases
it quadratically.
Early seminal studies reported frequency shifts ranging from a few
kilohertz to several hundred kilohertz as a consequence of geometric
miniaturization~\cite{Yazdi1998}.

\begin{figure}[t]
\centering
\includegraphics[scale=1.2]
{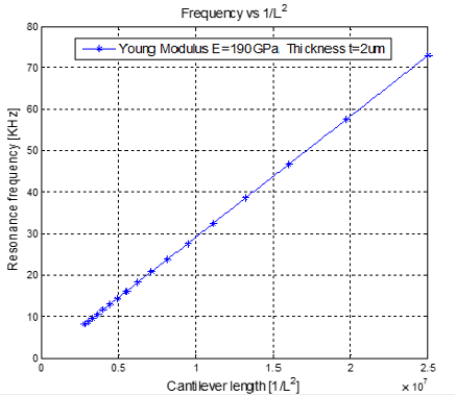}
\caption{Experimental relationship between natural frequency and the inverse
square of length ($1/L^{2}$) for silicon cantilevers with constant thickness
($\SI{2}{\micro\metre}$) and Young’s modulus ($\SI{190}{\giga\pascal}$). The
linear dependence confirms the theoretical scaling law for flexural beam
structures (reproduced from~\cite{Quinones-N2014}).}
\label{fig:Balken}
\end{figure}

The quadratic dependence of the natural frequency on the inverse structural
length can be demonstrated experimentally, and Figure~\ref{fig:Balken} shows
that
for a constant Young’s modulus and layer thickness, the resonance frequency
scales linearly with $1/L^{2}$. This form of dimensional scaling underpins the
dynamic behavior of many MEMS resonators.

Recent scaling models confirm that while higher resonance frequencies improve
dynamic performance, they reduce signal strength and thus the signal-to-noise
ratio owing to decreasing effective mass~\cite{Cullinan2012}.

A key aspect of mechanical scaling is the damping. Recent studies have shown
that
squeeze-film effects increase non-linearly as the gap width decreases and are
strongly influenced by turbulent gas flow at low pressures~\cite{Wang2022}.

Recent modeling quantifies the influence of cavity depth, gap geometry, and
ambient pressure~\cite{Wang2022a}, showing that as the ambient pressure
decreases
owing to the rarefied-gas effect, squeeze-film damping is reduced, and the
$Q$-factor correspondingly increases~\cite{Wang2022}. Experimental work also
demonstrates that the cavity depth in wafer-level packages is a crucial
parameter
affecting dissipative losses~\cite{Liu2022}. Studies on vacuum-sealed MEMS
sensors further showed that hermetic encapsulation directly leads to more
stable
$Q$-factors~\cite{Liu2022}. Thus, packaging has become a key parameter in
mechanical performance.

Recent concepts demonstrate that vacuum-sealed wafer-level packages 
stabilize
high $Q$-factors over long periods~\cite{DemirhanAydin2024}, whereas gas leaks
in non-hermetic packages lead to gradual degradation~\cite{Xu2023}.

Even photonic MEMS benefit from hermetic sealing, which simultaneously improves
the
mechanical stability and optical coupling~\cite{Jo2022}.

These findings build on classic work from the early 2000s and show that
vacuum-sealed packaging is now an established industrial solution, albeit one
associated with increased process complexity and cost.

In addition to dynamics and damping, the structural integrity of miniaturized
systems is becoming increasingly important. Surface roughness, crack
initiation, and fatigue effects play a far more dominant role in microscale
components
than in macroscopic components~\cite{Spearing2000}. Systematic reviews show
that reliability issues in MEMS are primarily determined by material fatigue,
stiction, and packaging stress, which together limit the service
life~\cite{Huang2012}. A recent study showed that combined mechanical and
thermal stresses significantly shorten the service life of MEMS inertial
sensors because coupling effects between temperature and vibration stress
dominate~\cite{Xu2024a}. Studies on the reliability of resonant MEMS have shown
that
design parameters, such as geometry, strain, and material selection, are
strongly
coupled with environmental influences, such as temperature cycling and
mechanical stresses.

The interaction of these factors leads to stress accumulation, material
fatigue, and drift, thereby significantly increasing the failure probability of
resonant structures~\cite{Xu2024a}. Additional review articles on resonant MEMS
highlight that temperature cycling and vibration stress, in particular, lead to
changes in natural frequency and gradual degradation, while packaging and
electrode geometry are key factors influencing the lifespan~\cite{Joshi2022}.

In summary, the mechanical effects highlight the ambivalence of
miniaturization:
increasing natural frequencies and improved dynamics are offset by higher
dissipative losses, growing dependence on packaging, and reduced structural
reliability. Mechanical scaling exemplifies how the limits of MEMS are
determined by the interplay of structural mechanics, material behavior, and
manufacturing technology, and how current developments attempt to shift these
limits in a controlled manner.

\subsection{Noise and reliability}
\label{ssec:Rauschen}

As miniaturization in MEMS technology advances, the signal-to-noise ratio
deteriorates significantly. Structural reductions not only lead to weaker
output signals but also cause thermal, thermomechanical, and especially $1/f$
noise to become dominant factors affecting device
stability~\cite{Cullinan2012}.

Thermal noise (Johnson--Nyquist noise) increases proportionally with
temperature
and bandwidth. In nanoscale structures, this effect is further amplified by
temperature fluctuations and material inhomogeneities~\cite{Mohd-Yasin2021}.

Thermomechanical noise arises from the random temperature-dependent motion of
the MEMS structure caused by Brownian motion. This mechanical agitation acts as
a random disturbance to the system, and therefore sets a limit on the smallest
detectable signal change.

Quantitatively, this force can be expressed as a spectral density:
\begin{equation}
F_{n,\mathrm{th}}=
\sqrt{\dfrac{4k_{\mathrm{B}}Tm\omega_{0}}{Q}}
\end{equation}
where $m$ denotes the moving mass, $\omega_{0}$ denotes the natural frequency,
and
$Q$
denotes
the mechanical quality factor. In MEMS devices, these losses become dominant
because of the extremely small mass involved.

$1/f$ noise (flicker noise) dominates at low frequencies and is particularly
critical in piezoelectric and capacitive readout circuits. The spectral density
typically follows the following equaation:
\begin{equation}
S(f)\propto
1/f^{\alpha}
\end{equation}
Thin-film structures are particularly susceptible to such noise sources,
particularly under mechanical stress and during material aging, as 
suggested by recent
studies~\cite{Maddipatla2025}.

Reliability issues in MEMS devices typically result from a combination of
material aging, structural weaknesses, and external stresses. Common causes of
failure include the following.
\begin{itemize}
\item Stiction
\item Cracking due to cyclic mechanical stress
\item Thermally induced stresses and delamination
\end{itemize}
An analysis of the critical failure mechanisms shows that the structural
integrity
decreases as the component size decreases. Design and process defects further
accelerate these effects~\cite{Maddipatla2025}. Similar noise signatures 
have also been successfully used as early indicators outside the MEMS context,
for
example in resonant coils used in MRI technology, where frequency fluctuations
indicate mechanical or thermal weaknesses~\cite{Mylostna2025}.

Packaging is increasingly recognized as a critical factor in controlling noise
behavior and ensuring reliability. In particular, hermetically sealed
enclosures help maintain high-quality factors by preventing gas leakage,
moisture ingress, and thermomechanical instability. Compared with battery
technologies, it is apparent that the discrepancy between laboratory data
and real-world operation is often related to packaging: internal short
circuits, thermal stress, and material degradation can only be effectively
prevented in practice through robust encapsulation~\cite{Zhu2025}.

Research has highlighted that noise and reliability define the physical limits
of
miniaturized MEMS. While thermal and mechanical noise are inherent, their
impact can be mitigated through material-optimized designs and advanced
packaging. It is crucial to treat reliability not as a late-stage correction
but as an integral part of the design process. Looking ahead, new opportunities
are emerging through AI-supported methods: adaptive filters, data-driven
prediction models, and noise-informed condition diagnostics can help detect
critical conditions at an early stage and dynamically extend the operational
limits of intelligent MEMS systems.

\section{Physical scaling effects in a systems context}
\label{sec:Physikalische Skalierungseffekte}

The scaling laws derived in Section~\ref{sec:Grundlagen} and the scaling
effects analyzed in Section~\ref{sec:Skalierungseffekte} show that
miniaturization does not merely affect the component level but also determines
the behavior of the entire MEMS systems. In this section, the findings
discussed
above are transferred to the system context. The aim is a literature-based
system analysis that links key system metrics -- resonance frequency, quality
factor, useful bandwidth, noise level, drift behavior, and lifetime -- with
documented design strategies.

This study examines how physically induced constraints and interactions
manifest in specific application fields, such as aerospace,
self-powered MEMS, biomedical implants, and frontier technologies such as
photonic MEMS. Each of these domains exemplifies specific types of stress:
mechanical (e.g. shock and vibration), thermal (temperature cycles and heat
conduction), radiation-induced (e.g. total ionising dose (TID) and Single
Event
Upsets (SEU)), fluid-related (humidity and permeation), electrical (EMC and
parasitic coupling), and biocompatibility-related (corrosion and drift).
Crucially, these stressors do not act in isolation, but interact with
materials, packaging, and electronic design.

The selected case studies are not intended to be exhaustive but rather to
illustrate an analytical framework: How can systemic MEMS limitations be
identified and deliberately overcome through the targeted integration of
mechanics, packaging, and readout technology?

\subsection{Mechanical and environmental stressors (aerospace)}
\label{ssec:LuR}

Aerospace is one of the primary fields of application for MEMS sensors, and 
high-acceleration mechanical shocks ($>10{,}000$\,$g$), severe vibration
profiles, cyclic temperature variations, and ionizing radiation directly affect
miniaturized structures, thereby significantly exacerbating physical
scaling effects~\cite{Gill2022}.

High-$g$ accelerometers and MEMS gyroscopes in particular reach their
technological limits under such conditions. Bias drift, material fatigue, and
reduced service life are typical consequences of the limited durability of
mechanical gyrostructures~\cite{Wang2024}.

A recent study showed that MEMS inertial switches for defense and aerospace
applications must be explicitly tested under extreme conditions, as
conventional miniaturization strategies fail when subjected to loads exceeding
$10{,}000$\,$g$~\cite{Wang2025b}. This affects not only the sensor elements
themselves, but also the mechanical structure of proof-of-mass systems,
whose behavior scales non-linearly under extreme loads.

One example of how such effects can be managed is the development of so-called
Shock-Protected Structures (SPS): by using additional spring-damping elements,
the energy input during sudden load changes is structurally distributed. This
improves the bias stability over the temperature range from
$\SI{-40}{\degreeCelsius}$ to $\SI{+80}{\degreeCelsius}$ and significantly
extends the service life compared to unprotected MEMS
systems~\cite{Xu2024b}.

\begin{figure}[t]
\centering
\includegraphics[scale=0.37]
{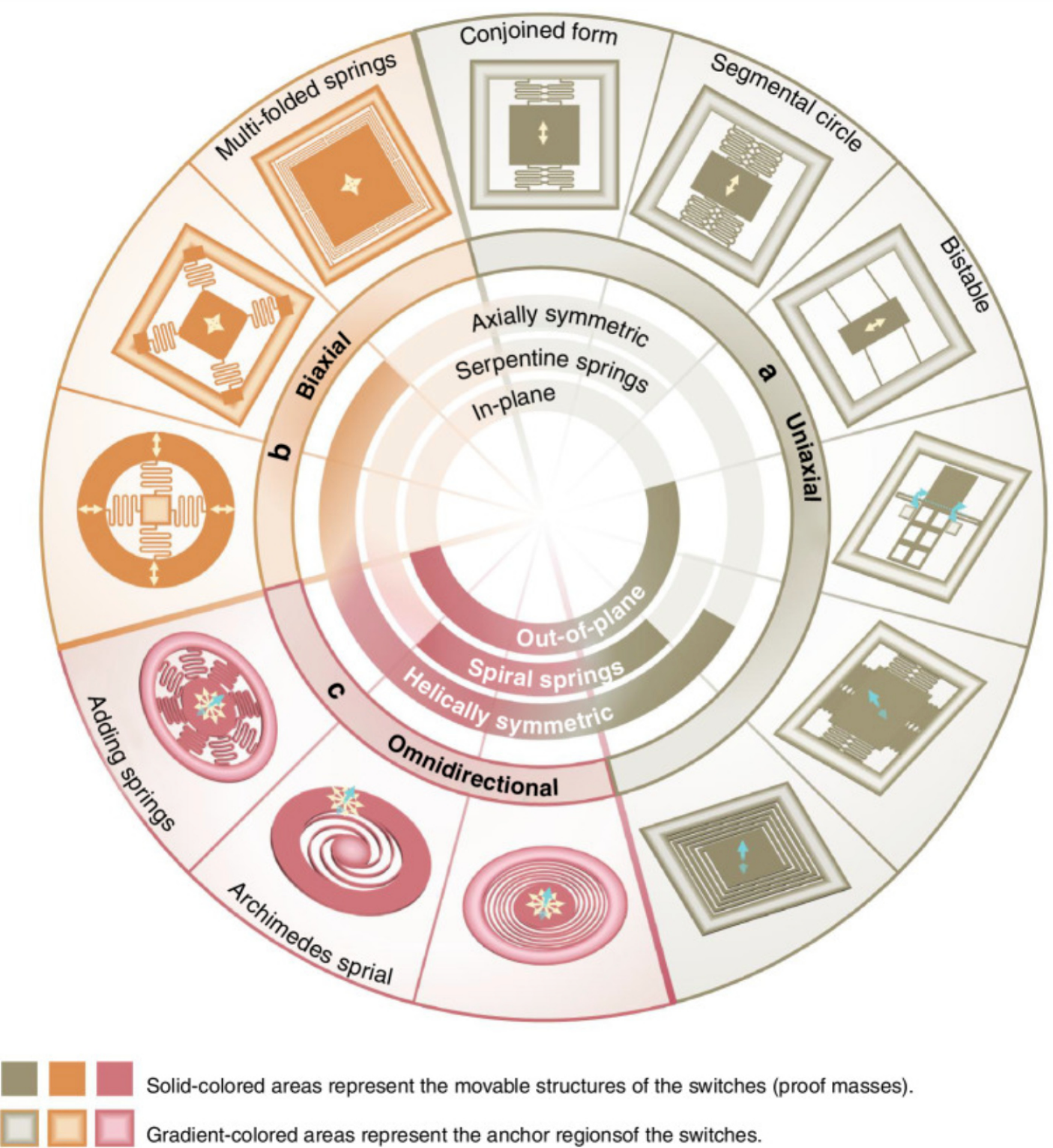}
\caption{Structural designs for MEMS suspensions used for directional
stabilisation under miniaturisation conditions. \textbf{(a)} Uniaxial systems
with axially symmetric or serpentine springs provide targeted sensitivity
whilst maintaining high directional stability. \textbf{(b)} Biaxial
configurations utilise helical or symmetrical spring systems to achieve uniform
compliance along two orthogonal in-plane axes. \textbf{(c)} Omnidirectional
designs employ spiral or multiple spring arms to homogenise stiffness in all
directions whilst simultaneously minimising the system footprint. These spring
structures compensate for typical scaling effects such as reduced structural
stiffness, directional instability, and temperature-sensitive displacements,
and are therefore essential for use in highly dynamic environments such as
aerospace (reproduced from~\cite{Wang2025b}).}
\label{fig:Strukturdesign}
\end{figure}

The key design parameters for managing these scaling effects are the
suspension
design and geometric symmetry of the spring systems. As shown in 
Figure~\ref{fig:Strukturdesign}, axially symmetric, serpentine-shaped, or
spiral-like spring structures are used to ensure directional stability,
vibration resilience, and shock distribution despite ongoing miniaturization.
Such structural designs not only allow directional selectivity (e.g. uniaxial
vs. omnidirectional) to be maintained but also functionally enhanced which is
a
decisive advantage in systems operating under random or multiaxial
loads.

Taken together, these case studies demonstrate that MEMS systems in aerospace
are constrained not only by the physical limits of miniaturization but
also by the ability to systematically compensate for scaling effects through
structural and mechanical measures such as suspension design, packaging, and
contact-mechanical optimization. Therefore, the design of a mechanical
substructure
is a key factor in ensuring reliable MEMS functionality under
environmental stress.

\subsection{Energy conversion and bandwidth (self-sustaining MEMS)}
\label{ssec:Autarke MEMS}

Autonomous MEMS sensors and actuator systems are becoming increasingly
important in environments where maintenance is limited, such as space
platforms or
implantable systems. The aim was to ensure stable operation over long periods
with minimal energy consumption. The following findings are based on a
literature review of current reviews and comparative studies (2018–2024) that
systematically compare scaling effects, bandwidth characteristics, and
packaging effects.

Three main approaches currently dominate this field of research: piezoelectric
vibration harvesting, thermoelectric generators (TEGs), and hybrid-coupled
architectures.

Recent review articles show that piezoelectric harvesters, when subjected to
appropriate mechanical excitation, can generate high-voltage and high-energy
signals but remain narrowband owing to their resonance
characteristics~\cite{Jiang2021}. As the structure size decreases, the natural
frequency $f_{0}$ and quality factor $Q$ change disproportionately, causing
the usable bandwidth $\Delta f \approx f_{0}/Q$ to decrease~\cite{Tian2018}.
This relationship shifts the focus from the maximum coupling efficiency to
spectral
robustness.

To increase the bandwidth, non-linear structures (bistable or multistable),
frequency up-conversion, and multimode designs have been employed. Studies
have shown
that
frequency up-conversion concepts can increase the usable bandwidth by a factor
of two to five, while the output voltage decreases only
moderately~\cite{Jiang2021}.

Simultaneously, TEGs offer an alternative route to energy self-sufficiency:
they have no moving parts, exhibit potentially high efficiency at temperature
differences above $\SI{20}{\kelvin}$, and are therefore of interest for
long-term applications. However, in MEMS form factors the limits are
imposed
by thermal packaging, specifically heat conduction, insulation, and contact
resistance~\cite{Sanin-Villa2022}. Therefore, the net energy yield 
depends
more
on the integration of the heat flow architecture and package design than on the
semiconductor material used~\cite{Jaziri2020}.

The following consistent design principles can be derived from the analysed
studies:
\begin{itemize}
\item Bandwidth: For a given excitation spectrum $A(f)$,
$\int \left|H(f)\right|^{2}A(f),\mathrm{d}f$ is often more relevant than the
peak power at $f_{0}$; broadband or adaptive systems demonstrate greater
robustness against environmental drift~\cite{Tian2018}.
\item Packaging is a key factor in performance and reliability: mechanical
damping, thermal boundary layers, and electrical losses collectively determine
net yield~\cite{Sanin-Villa2022}.
\item Electronic co-design: Rectification, buffering, and adaptive control
(e.g. $Q$-matching) influence efficiency and drift behavior, particularly in
long-term stable MEMS systems~\cite{Jiang2021}.
\item Long-term reliability: The limiting factor is rarely the peak power, but
rather stability under humidity, material fatigue, and packaging
failure~\cite{Jaziri2020}.
\end{itemize}
These principles link the previously derived physical scaling laws with
real-world system architectures discussed in the following sections. The next
generation of energy-autonomous MEMS platforms will need to treat mechanics,
packaging, and electronics as an integrated unit, and miniaturization
will realize
its full potential for efficiency and reliability.

\subsection{Thermal and hermetic coupling (biomedical MEMS)}
\label{ssec:Biomedizinische MEMS}

In biomedical MEMS, thermal and hermetic coupling effects represent
some of the key physical challenges. Unlike the aerospace sector, where
mechanical and thermal stressors dominate, moisture, ion diffusion, and
biological deposits are the primary concerns. These factors directly affect the
electrothermal and mechanical coupling pathways and exacerbate the
scaling-related sensitivity to drift, aging, and material failure.

Hermetic sealing is essential for preventing long-term drift and loss of
function.
Even low leakage rates alter the cavity atmosphere and reduce the quality
factor $Q$ -- a typical miniaturization effect with systemic
consequences~\cite{You2022}. Moisture ingress through adhesive or polymer bonds
leads to material embrittlement and interface
degradation in the long term~\cite{Wu2021}.

\begin{figure}[t]
\centering
\includegraphics[scale=0.75]
{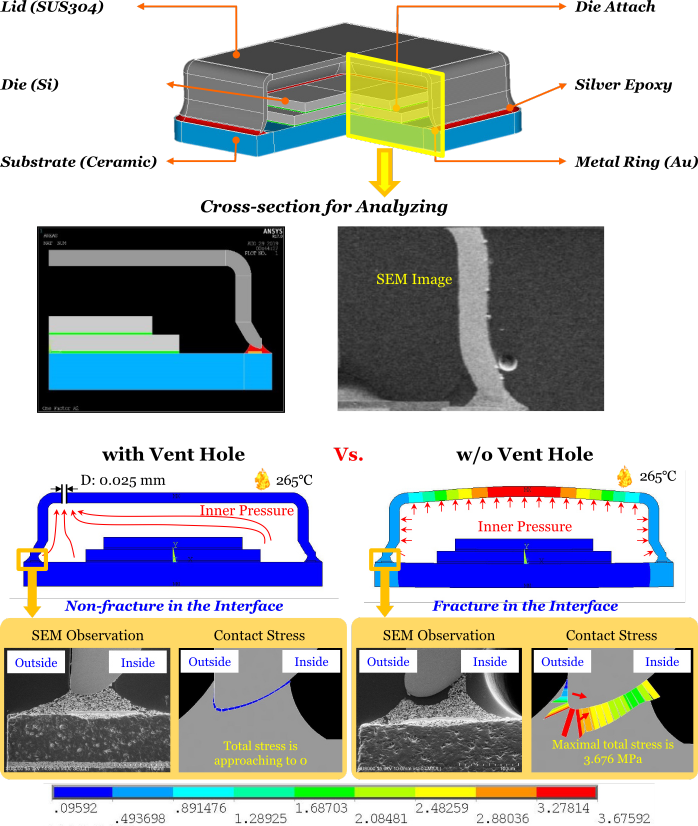}
\caption{Cross-sectional view of a hermetic MEMS package with a metal cap,
epoxy bonding, and a vent hole, according to~\cite{Wu2021}. \textbf{Top:}
Finite element model of a MEMS sensor with a metal cap, silver-epoxy adhesive,
and internal cavity at $\SI{265}{\degreeCelsius}$. \textbf{Bottom left:} With a
vent hole, the internal pressure remains controlled, the contact stress is
negligible, and the interface remains intact. \textbf{Bottom right:} Without
venting, the contact stress locally rises to $\SI{3.676}{\mega\pascal}$,
resulting in failure at the metal-adhesive interface. The combination of
numerical simulation and SEM findings shows that reduced cavity volumes
increase susceptibility to failure under thermomechanical stress -- a key
scaling effect in hermetically sealed MEMS (adapted from~\cite{Wu2021}).}
\label{fig:Struktur}
\end{figure}

Figure~\ref{fig:Struktur} shows critical effects of such effects in
miniaturized systems. It illustrates, for example, how thermal stress
translates into scaling-related failure mechanisms.

A finite element analysis and the accompanying SEM study investigated the
influence
of a vent hole with a diameter of $D=\SI{0.025}{\milli\metre}$ in a
miniaturized MEMS package. The top image (Figure~\ref{fig:Struktur}) shows a
schematic of the model structure with a silver-epoxy adhesive, metal cap, and
internal cavity. At $\SI{265}{\degreeCelsius}$ -- as occurs during the
reflow
process -- significant pressure builds up in the absence of venting, leading to
a local stress peak of over $\SI{3.6}{\mega\pascal}$ at the lower cover
interface. The result is interfacial failure, as evidenced by the fracture
cracks
observed in the SEM images, with venting the pressure balance remained
stable, the interfacial stress was negligible, and the structure remained
intact.

The described scenario illustrates a typical physical scaling effect: the
smaller the cavity volume, the more sensitive the system is to
thermally induced pressure differentials. The lack of buffer space amplifies
mechanical interfacial stresses and increases the likelihood of
packaging-induced failures.

Biological environments exacerbate these effects; pH fluctuations, ion
migration, and biological deposits cause parasitic currents and accelerate the
corrosion of housing metals. Review articles group these influences under the
concept of ``bio-hermeticity'' and emphasize the need for biocompatible
multi-material barrier designs~\cite{Jiang2009}.

Current developments go beyond sealing by integrating packaging as a
functional component of the system. Thin-film barriers made of
$\mathrm{SiN}{x}$, $\mathrm{Al}{2}\mathrm{O}_{3}$, or DLC are combined with
flexible substrates to limit moisture diffusion while ensuring thermal
adaptation to biological tissues~\cite{You2022}. These materials must be both
chemically inert and mechanically adaptable, as miniaturization amplifies
the local
temperature gradients, which in turn promotes offset and frequency drift.

Thermal coupling between the sensor, housing, and biological
environment also becomes more significant as the system size decreases, which
reduces the service life of the sealing layers, whereas excessive
insulation causes temperature accumulation and signal drift. Studies have 
shown
that
even differences in thermal conductivity in the range of a few
$\SI{}{\watt\per\metre\per\kelvin}$ have measurable effects on noise and offset
behavior~\cite{Yue2020}.

This gives rise to several consistent design principles:
\begin{enumerate}
\item \textit{Thermal coupling is a key design parameter}, and heat conduction
and
dissipation are integral parts of the system design because they directly
influence
drift, noise, and resonance behavior~\cite{Yue2020}.
\item \textit{Sealing performance over lifetime}: Time-dependent permeation
through multi-layer systems determines the functional lifetime more strongly
than the initial seal quality~\cite{You2022}.
\item \textit{Biocompatible integration}: Barrier layers must be chemically
inert, biocompatible, and mechanically flexible to stabilize the
interfacial behavior between MEMS and tissue~\cite{Jiang2009}.
\item \textit{Long-term stability}: Humidity and temperature cycles must be
modeled as coupled stresses because they synergistically accelerate material
fatigue and crack formation~\cite{Wu2021}.
\end{enumerate}
These relationships form the bridge from physically dominated MEMS structures
(subsections~\ref{ssec:LuR} and~\ref{ssec:Autarke MEMS}) to biointegrated
systems, in which scaling effects in packaging, drift, and coupling can no
longer be considered separately. The following
subsection~\ref{ssec:Medizinische MEMS} shows how specific designs -- for
example, implantable pressure sensors and neuro-MEMS -- address these
limitations
and which architectures prove robust against scaling effects.

\subsection{Medical MEMS}
\label{ssec:Medizinische MEMS}

Implantable MEMS systems present a physically related but fundamentally
different application challenge compared with MEMS in the aerospace sector:
continuous and precise \textit{in vivo} measurement while simultaneously
meeting stringent requirements for biocompatibility, drift stability, hermetic
packaging, wireless data transmission, and power supply. The literature
distinguishes between these two main technological approaches.
\begin{itemize}
\item \textit{Passive implantable sensors}, such as $LC$-based systems or
acoustically tunable microresonators, enable compact, battery-free designs but
rely on external readout fields and exhibit limited
calibratability~\cite{Kassanos2024}.
\item \textit{Active MEMS systems} with local signal processing provide more
precise data and greater autonomy but place high demands on power supply,
packaging, and heat dissipation~\cite{Xu2025}.
\end{itemize}
\vspace{2mm}
\textit{Systemic challenge:}\\
Clinically robust solutions have been established, particularly in cardiology,
for example, in the monitoring of pulmonary artery
pressure (CardioMEMS) or myocardial strain. It is evident that not the
transduction principle, but
primarily the packaging and electrical feedthroughs, limits the service
life~\cite{Ciotola2024}.

\vspace{2mm}
\noindent\textit{Scale-dependent boundary phenomena:}\\
As miniaturization increases, viscoelastic damping through tissue, surface
forces, moisture, and ion ingress becomes dominant. Review articles
emphasize the importance of hermetic packaging, typically based on
titanium/ceramic housings with glass or $\mathrm{Al}{2}\mathrm{O}{3}$
feedthroughs, to maintain drift stability and electrical
insulation~\cite{You2022}, \cite{Li2025a}.

\vspace{2mm}
\noindent\textit{Wireless coupling:}\\
Battery-free $LC$ sensors are becoming increasingly important because they
reduce
the overall volume and improve implant safety. At the same time, the
sensitivity
to
miniaturization effects increases: antenna design, coupling efficiency, and
signal quality must be optimized within severely constrained geometric degrees
of freedom~\cite{Xu2025}. This trade-off between miniaturization and
functionality is a prime example of scaling-related system limitations.

\begin{figure}[t]
\centering
\includegraphics[scale=1.15]
{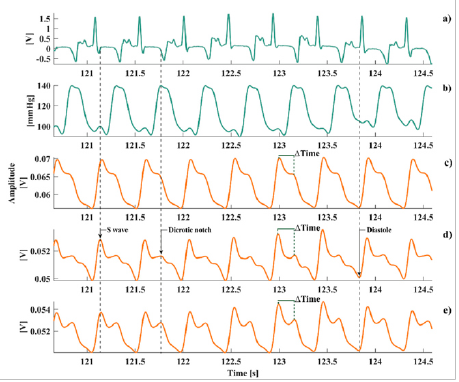}
\caption{Comparison between physiological reference signals -- \textbf{(a)}
electrocardiogram (ECG) and \textbf{(b)} arterial blood pressure (ABP) -- and
the output signals of an epicardially implanted piezoresistive MEMS sensor
(\textbf{(c–e)}: channels S3, S2, and S1). The signal waveforms of the MEMS
channels show characteristic synchronisation with cardiac events -- including
the S-wave and dicrotic notch -- and illustrate the functional coupling to the
mechanical activity of the heart. The measured time difference
($\Delta\mathrm{Time}$) between the peaks is used to derive physiological
parameters. The results demonstrate that, despite miniaturised structures,
high-resolution and physiologically consistent signal processing is possible
\textit{in vivo} -- a core requirement for scaled MEMS in implantable
applications (reproduced from~\cite{Zinno2024}).}
\label{fig:EKG}
\end{figure}

\vspace{2mm}
\noindent\textit{Case study: Epicardially implanted LV MEMS sensor}\\
Zinno et al.~\cite{Zinno2024} demonstrated the implantation of a piezoresistive
MEMS sensor for the continuous monitoring of left ventricular activity over a
period of up to 120 days in a living organism. The sensor is characterized by a
miniaturized design that enables epicardial coupling with minimal intervention.
Figure~\ref{fig:EKG} shows an example of the temporal signal response of the
implanted system compared to the reference signals (e.g. blood pressure and
electrocardiogram (ECG)).
Despite the significant tissue attenuation, the sensor signal remained stable
and
usable. 

This observation highlights a key physical scaling effect: as mass decreases,
mechanical coupling diminishes, whereas sensitivity to viscoelastic damping and
thermal drift increases. Resonance-based designs with high-$Q$ specifications
lose their effectiveness in such an environment. Instead, broadband-sensitive
structures were implemented that are less susceptible to damping effects, a
deliberate system design choice intended to counter scaling-related
limitations.

Further effects of miniaturization become apparent in packaging: the
increased surface-to-volume ratio makes hermetic sealing a dominant parameter
for long-term stability. The authors employed a multi-layer titanium/polymer
seal
with defined interface zones to compensate for micro-motion artifacts and
material fatigue. Figure~\ref{fig:EKG} shows the explanted sensor system after
$120$ days, with the mechanical integrity and packaging function fully
preserved, providing evidence of packaging-based drift control despite a
biologically
aggressive environment.

The telemetry of the system is based on inductive coupling, the efficiency of
which
is limited by the reduced antenna area and tissue attenuation. However, the
setup used demonstrates that, despite physical limitations in wireless power
transmission, continuous data transmission can be successfully achieved.

\vspace{2mm}
\noindent\textit{Scaling considerations:}\\
The case study demonstrates that physical scaling effects -- in particular
mechanical damping, packaging-induced drift, and antenna minimization -- in
bio-integrated MEMS systems can only be addressed through the systemic coupling
of mechanics, packaging, and electronics. This work further demonstrates that
classical design objectives, such as maximum sensitivity under real operating
conditions, must sometimes be subordinated if scaling is to be successfully
implemented at the system level.

\vspace{2mm}
\noindent Three key technical issues become apparent:\\
\begin{enumerate}
\item \textit{Tissue attenuation} reduces amplitudes $\rightarrow$ solution:
highly robust, broadband-sensitive structures instead of resonance-based
narrowband designs.
\item \textit{Packaging} dominates drift behavior $\rightarrow$ solution:
multi-layer titanium/polymer encapsulation with defined feedthroughs and
compliant interface layers to counteract micromotion artifacts.
\item \textit{Telemetry} must function through tissue at low power
$\rightarrow$ solution: inductive or UHF-based coupling with an optimized
antenna
design.
\end{enumerate}

\vspace{2mm}
\noindent This study demonstrated reliable technical functionality and
highlighted the potential of closed-loop therapies. A complementary clinical
study confirms continuous 24-hour data transmission in
humans~\cite{Wright2024}.

\vspace{2mm}
\noindent \textit{Systematic assessment of key challenges}\\
Three principles emerge from the case studies and reviews:\\
\begin{itemize}
\item \textit{Packaging} $=$ \textit{Performance}: Hermetic encapsulation,
feedthroughs, and material integrity are crucial for drift, noise, and failure
rate, particularly in long-term applications~\cite{You2022},
\cite{Ciotola2024}.
\item \textit{Bandwidth} $>$ \textit{Sensitivity}: In viscoelastic tissue,
broadband-robust sensor designs predominate, as narrowband resonance structures
often become ineffective owing to damping~\cite{Zinno2024},
\cite{Dalrymple2025}.
\item \textit{Energy and Telemetry as System Axes}: Battery-free sensors reduce
risks, but require precise coupling. Active systems gain functionality yet
remain limited by packaging~\cite{Kassanos2024}, \cite{Xu2025}.
\end{itemize}

\vspace{2mm}
\noindent
It follows that clinical maturity can only be achieved when mechanics
(coupling), hermeticity (drift), and telemetry (data density) are considered
and optimized as interdependent systems, which links
the
technological foundations from Section~\ref{sec:Grundlagen} with the practical
realities of medical MEMS.

\subsection{Frontier technologies (photonics and hybrid MEMS)}
\label{ssec:Grenzbereich}

``Emerging MEMS concepts'' represent not merely technological innovations, but
a paradigm shift: away from purely structural and material design towards the
close integration of physical, electronic, and process-engineering levels.
These three technological areas illustrate this transition.

First, photonic MEMS demonstrate how optical and mechanical functionalities
can
be combined under foundry-compatible conditions. The recent demonstration of
fully wafer-level hermetic integration of grating couplers (diffractive light
couplers) and electrical through-silicon vias shows that high-$Q$ MEMS do not
necessarily rely on proprietary specialized processes. Instead, the
required hermeticity can be achieved via low-temperature thermocompression, w
hich has a direct effect on attenuation, reliability, and
scalability~\cite{Jo2022}.

Another frontier emerges when quantum-scale MEMS mechanical elements are
entangled with optical coherence, for example, via NV centers in diamonds that
are hybrid-integrated onto photonic platforms. The requirements for loss
minimization, mechanical stress stability, and thermal insulation are so
stringent that conventional MEMS design rules are beginning to shift: the
mechanics must become ``quantum-compatible.'' Review articles have already
outlined roadmaps for integrated quantum registers and scalable
sensing~\cite{Katsumi2025}.

While photonic MEMS increase the depth of integration and bring quantum
photonics close to the sensitivity limits of measurable variables,
\textit{bioresorbable MEMS} open up an entirely different perspective:
temporary, self-degrading implants. The focus here is less on longevity and
more on controlled functionality over defined periods. The sensors must
communicate wirelessly while simultaneously degrading in a chemically
triggered manner. Material systems such as magnesium, PLA, and silk, as well as
sophisticated barrier layers, are currently at the center of
research~\cite{Chu2025}.

All three approaches have in common that traditional design metrics, 
such as sensitivity to the primary measurement variable or linear dynamic
range, 
are no longer sufficient when considered in isolation. Instead, drift
stability, frequency stability, packaging, and electronic control are emerging
as equally important system-level factors, as demonstrated in the following
recent
case
study.

\vspace{2mm}
\noindent \textit{Case study: Non-linearity-compensated Si-MEMS resonator}\\
Xu et al. demonstrated a silicon MEMS resonator that achieved a frequency
stability of $\pm\SI{14}{ppb}$ -- a previously unmatched value~\cite{Xu2025}.
In
the first step, the temperature was stabilized within the
$\SI{}{\milli\kelvin}$
range using an external control module. The second crucial step specifically
exploits Duffing non-linearity, that is the dependence of the resonance
frequency
on amplitude for the active compensation of residual drift. This results in
an adaptive system that responds to environmental changes without requiring
redesign of the resonator itself.
This study is not only relevant technologically but also
systemically, demonstrating that a high $Q$ alone is not sufficient; the
decisive factor is
the interplay between geometry, control, and thermal design. In this context,
the aspects of mechanical damping, non-linearity management, and packaging as 
control structures, as discussed in Section~\ref{sec:Grundlagen}, are
systemically interlinked.

\begin{figure}[t]
\centering
\includegraphics[scale=0.6]
{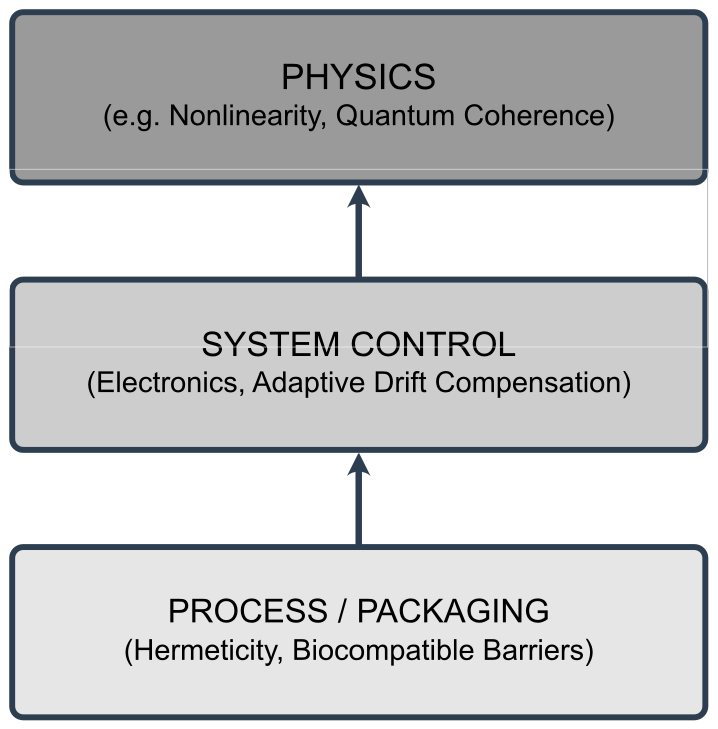}
\caption{Triadic system architecture of future MEMS.
\textbf{Physical level:} Core mechanisms such as non-linearity, quantum
coherence, or thermal coupling.
\textbf{Control level:} Adaptive electronics, drift compensation, and
frequency-stabilising feedback.
\textbf{Process and packaging level:} Hermetic sealing, biocompatible barriers,
and foundry-compatible integration.}
\label{fig:Triade}
\end{figure}

Taking these three aspects into account and integrating them forms the
technological backbone of future MEMS, and is a prerequisite for system-level
maturity.

\vspace{2mm}
\noindent \textit{Assessment: Triadic system architecture as a vision for the
future}\\
Emerging MEMS concepts cannot be reduced to individual technology lines but are
based on an expanded understanding of MEMS, characterised by the following
structural principles:
\begin{itemize}
\item \textit{Photonics systems} demonstrate foundry-compatible hermetic
sealing for optomechanical coupling.
\item \textit{Quantum MEMS} push the boundaries of mechanical design through
highly sensitive optical systems.
\item \textit{Bioresorbable MEMS} shift the design space towards moisture
control and controlled permeation.
\item \textit{Non-linearity-based control mechanisms} offer new tools for drift
compensation beyond purely geometric solutions.
\end{itemize}
The common thread is \textit{physics}, \textit{process integration} and
\textit{system control}. These design axes define the structural space
for next-generation MEMS.

\subsection{Synthesis and design guidelines}
\label{ssec:Synthese}
\begin{table}[t]
\renewcommand{\arraystretch}{1.2}
\newcolumntype{P}[1]{>{\centering\arraybackslash}p{#1}}
\caption
{Design levers and system metrics in MEMS}
\label{tab:Hebel}
\centering
\begin{tabular}{P{3.3cm}P{2.0cm}P{4.0cm}P{4.2cm}}
\hline\noalign{\smallskip}
\textbf{System size}
&    \textbf{Target size}
&    \textbf{Design lever}
&    \textbf{Scaling side effect}
	\\		
	\noalign{\smallskip}\hline\noalign{\smallskip}	
Noise level (NEP/NEA)    
&    Lowest detectable signal      
&    Mounting, feedthrough design, electronic readout (chopper, lock-in) 
&    Noise $\uparrow$ with miniaturisation, poor coupling 					
	\\
	\noalign{\smallskip}\hline\noalign{\smallskip}
Drift (offset, bias)
&    Minimal long-term drift     
&    Hermetic sealing, barrier layers, adaptive compensation         
&    Increased permeation, ageing of materials 						
	\\
	\noalign{\smallskip}\hline\noalign{\smallskip}
Service life / MTTF
&    Maximum operating time     
&    Material selection, packaging, interface design         
&    Fatigue, leakage, interface failure 						
	\\
	\noalign{\smallskip}\hline\noalign{\smallskip}
\end{tabular}
\end{table}
The results compiled in the preceding sections show that the performance limits
of modern MEMS are not determined by isolated components, but rather by the
interaction between mechanics, packaging, and electronics. High-quality factors
improve the resolution and noise performance, but narrow the usable bandwidth.
Vacuum and hermetic measures stabilize drift and $Q$ but increase process
complexity and thermal inertia. Electronic control and readout ultimately shift
the boundary between ``component-driven'' and ``system-driven'' behaviors.
Therefore, it
is
crucial to coherently define the system window, comprising the
excitation spectrum, mechanical response, packaging-induced damping, and
electrical signal processing, at an early stage.

Applications in the aerospace sector demonstrate that robustness against
vibration, shock, and radiation cannot be ``added'' at a later stage but must
be incorporated into the design from the outset, both in layout and
encapsulation architecture. In medical implants, on the other hand, the physics
of the interface with soft, viscoelastic tissue is paramount: here, broadband,
low-drift coupling trumps the narrowband peak sensitivity, whereas hermetic
sealing
and feedthroughs determine the service life. In self-powered MEMS platforms,
energy harvesting via piezoelectric, thermoelectric, or hybrid methods must
be closely coordinated with damping, resonance bandwidth, and conversion
electronics. Emerging MEMS technologies demonstrate that non-linear dynamics,
combined with control, can open a second design axis alongside geometry and
materials, enabling frequency stability in the ppb range to be achieved
without fundamentally altering the physical design.

The practical rule of thumb is as follows. First, the real-world environment
is
measured
(spectra, temperature/humidity profiles, shock, and radiation levels), from
which the transduction principle and target $Q$ are derived. Subsequently,
packaging routes (vacuum, barrier, and feedthrough concepts) are defined before
the electronics close the remaining delta (e.g. rectification/MPPT,
chopper/lock-in, PLL/Allan optimization, or non-linearity-based drift
compensation). The quality of the overall result was assessed using system
metrics, such as Allan variance, NEA/NEP, MTTF, leakage rate, and $\Delta
f/\Delta T$, rather than individual parameters.

Table~\ref{tab:Hebel} summarizes the most important target parameters and
control levers, and lists the side effects arising from scaling.

\section{Discussion}
\label{sec:Diskussion}

In light of the central research question of how physical scaling laws shape
the
function, sensitivity, and reliability of modern MEMS systems and the guiding
thesis that miniaturization not only imposes limitations but also opens up
design possibilities, a consistent picture emerges: the performance of
microelectromechanical systems does not arise from individual parameters, but
from the coherent coupling of structural physics, packaging, and system
control.

First, it was confirmed that the traditional benefits of miniaturization, such
as
increased natural frequencies or improved coupling, are mitigated by
non-linear effects, thermal noise, and mechanical sensitivity. Scaling shifts
the balance of forces and creates interfaces, defects, and packaging
integrity-dominated factors. Electrostatic, piezoelectric, thermal, and
mechanical systems exhibit specific limitations, from the pull-in effect to
noise dominance, which must be actively considered in modern designs.

Second, packaging has evolved from a passive protective measure to an
active performance factor. Hermetic sealing, thermal coupling, and
biocompatible barrier layers influence the drift, noise levels, and service
life.
Case studies from the aerospace and medical technology sectors show that
packaging-related effects often make a difference between laboratory data and
real-world operational capability.

Third, the systemic case analysis shows that miniaturization is only robust
if real-world environmental conditions (mechanical, thermal, or
biological) are considered at an early stage of the design process.
Energy-autonomous MEMS, bio-integrated implants, and emerging MEMS concepts
demonstrate that structural mechanics, material behavior, and electronics must
be considered as interconnected overall systems.

This perspective marks a paradigm shift: MEMS design is shifting from
component-oriented optimization towards a triadic architecture — physics
$\times$ packaging $\times$ control. It is only through simultaneous
optimization that system maturity can be achieved.

It follows from the discussion that physical scaling laws are not merely
limitations; they provide a precise framework for system-centered MEMS
development. Future generations of MEMS will no longer be designed as
individual components, but as adaptive microsystems with integrated physical,
process, and control coupling.

\section{Outlook}
\label{sec:Ausblick}

The results show that the performance of modern MEMS depends less on
isolated component parameters than on a closed-loop system comprising
excitation, mechanical response, packaging-induced damping, and
sensing/control. Miniaturization enables higher natural frequencies and lower
detection limits but simultaneously shifts the dominance from volume to surface
effects: squeeze-film and anchoring losses intensify, drift and permeation
become more pronounced, and the usable bandwidth narrows as $Q$ increases.
Hermetic wafer-level encapsulation stabilizes quality and frequency, but
demands
thermal stability and high process quality. Electronics and control -- from
chopper/lock-in through PLL/Allan optimization to non-linearity-based drift
compensation, thus becoming equally important levers alongside geometry and
materials.

\vspace{2mm}
\noindent \textit{Research agenda: Five key areas of development}\\
\begin{enumerate}
\item \textit{Drift control}: Can ppb-level stability be achieved under
real-world temperature cycles through on-chip control and by exploiting
non-linearity — without a redesign?
\item \textit{Long-term hermeticity}: Which models and protocols allow reliable
prediction of leakage rates, $Q$ degradation, and frequency drift over $\geq
12$ months?
\item \textit{Broadband harvesters}: How can the robust average power under
real-world load profiles (e.g. spaceflight, in vivo) be demonstrated — beyond
laboratory records?
\item \textit{Radiation hardening}: How can design, derate, and error
correction be calibrated so that the TID/SEE effects are reliably tolerated in
orbit?
\item \textit{Emerging MEMS concepts}: How can photonic, optomechanical, and
bioresorbable systems be developed using validated stability metrics?
\end{enumerate}

\vspace{2mm}
The implications for future generations of MEMS are clear: Integrated timing
references at the ppb level can reduce reliance on quartz crystals in SoCs.
Battery-free sensor technology -- whether in the cockpit, cargo hold, or
clinical setting -- becomes a realistic prospect when the bandwidth, coupling,
and power path are optimized together. Foundry-compatible hermetic packaging
with optical and electrical feedthroughs converts photonic MEMS into a standard
IP.
Standardized qualification pathways that link digital twin models with
HALT/HASS, humidity/temperature, and radiation protocols shift the focus from
laboratory feasibility to predictable field performance.

Anyone who understands the key physical constraints of the MEMS class in
question, identifies the scaling trade-offs, and considers packaging and
control on an equal footing can scale up from measurement curves to robust
products -- in clinical settings, cockpits, and orbit.

\printbibliography

\end{document}